\documentclass[conference]{IEEEtran}
\IEEEoverridecommandlockouts
\usepackage{url}
\usepackage{multirow}
\usepackage{multicol}
\usepackage{booktabs}
\usepackage{makecell}
\usepackage{cite}
\usepackage{amsmath,amssymb,amsfonts}
\usepackage{algorithmic}
\usepackage{graphicx}
\usepackage{textcomp}
\usepackage{xcolor}
\def\BibTeX{{\rm B\kern-.05em{\sc i\kern-.025em b}\kern-.08em
    T\kern-.1667em\lower.7ex\hbox{E}\kern-.125emX}}
\begin{document}

\title{Design Space Exploration of SNOW-V Authenticated Encryption Hardware in 65nm for\\ 5G Applications}

\author{
\IEEEauthorblockN{
Samarth Shivakumar Titti\textsuperscript{1},
Biplab Das S\textsuperscript{1}, 
Shreyas Sen\textsuperscript{2}, 
Angshuman Karmakar\textsuperscript{3},
Debayan Das\textsuperscript{1}
}
\IEEEauthorblockA{
\textsuperscript{1}\textit{Department of Electronic Systems Engineering}, Indian Institute of Science, Bengaluru, India \\
\textsuperscript{2}\textit{School of Electrical and Computer Engineering}, Purdue University, USA \\
\textsuperscript{3}\textit{Department of Computer Science and Engineering}, Indian Institute of Technology Kanpur, India \\
samarthst@iisc.ac.in
}
}

\maketitle
\begin{abstract}
Cellular networks have evolved from voice-centric systems to high-throughput data networks, increasing the relevance of stream ciphers for wireless security. In contrast to block ciphers designed primarily for bulk data encryption, stream ciphers inherently match the latency-sensitive, energy-constrained, and real-time operational requirements of emerging 5G systems, offering superior throughput-per-area efficiency with iso-security guarantees. Among the stream cipher candidates, SNOW-V offers strong security and authenticated encryption. However, the hardware design space remains largely unexplored. This work presents a design space analysis of SNOW-V Galois Counter Mode (GCM) implementations in 65nm CMOS technology, targeting practical deployment scenarios. We explore two datapath organizations: a 64-bit version optimized for area and a 128-bit version optimized for throughput. 
Optimizing across adder, S-box, and GHASH design variants, the proposed implementations improve throughput while reducing area compared with prior designs. The results identify efficient operating points for secure wireless hardware and provide practical design guidance for SNOW-V-GCM accelerators.
\end{abstract}


\section{Introduction}

\begin{figure} [t]
    \centering
    \includegraphics[width=1\linewidth]{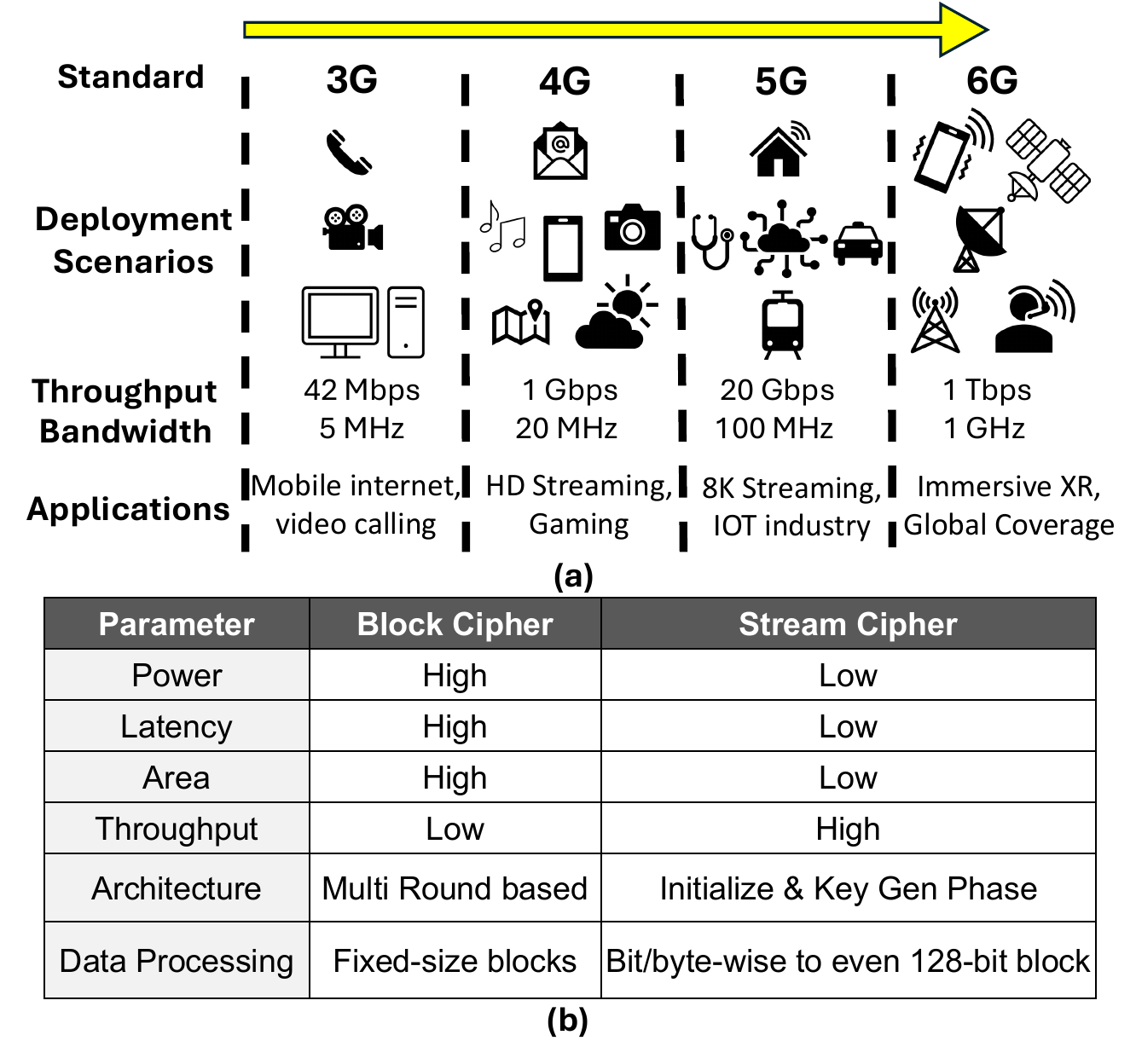}
    \vspace{-8mm}
    \caption{(a) Trends in communication standards and associated applications based on throughput and bandwidth requirements. (b) Qualitative comparison between block and stream cipher architectures.}
    \vspace{-6mm}
    \label{fig:Introduction}
\end{figure}

The transition of cellular communication systems from 3G to 4G LTE and 5G has significantly increased both data rates and the diversity of supported applications. While 3G systems primarily targeted voice and low-rate data services, 4G enabled mobile broadband applications such as high-definition video streaming and cloud connectivity, and 5G further expands capabilities to include enhanced mobile broadband, ultra-reliable low-latency communication, and massive machine-type communication, supporting applications such as autonomous systems, industrial automation, and large-scale IoT deployments as seen in Fig. \ref{fig:Introduction}(a). This progression toward high-throughput, latency-critical applications imposes stringent requirements on the underlying security architecture, where confidentiality engines must sustain multi-Gbps data rates with minimal latency, particularly in real-time and control-oriented scenarios, while also meeting strict resource constraints driven by the widespread deployment of edge devices and IoT nodes.

\subsection{Motivation}
Block ciphers and stream ciphers exhibit fundamentally different trade-offs in implementation efficiency and performance. Block ciphers, such as AES, operate on fixed-size data blocks (128 bits) using multi-round transformations, resulting in relatively higher power consumption, larger area, and increased latency due to round-based processing. In contrast, stream ciphers, such as SNOW-V, employ an initialization and key generation phase followed by continuous data processing, enabling bit, byte, or word-wise encryption (Fig.\ref{fig:Introduction}(b)). This streaming operation reduces latency and area while improving energy efficiency and throughput, making stream ciphers more suitable for high-speed and energy-constrained applications. This work explores the stream cipher SNOW-V-Galois Counter Mode (GCM) design space to quantify trade-offs in throughput, energy, and implementation complexity for authenticated encryption in next-generation wireless security.

 The stream cipher SNOW-V, integrated into 3GPP's security framework \cite{ekdahl_new_2019}, supports continuous keystream generation, which is ideally suited to high-rate wireless data streams. Despite standardization by 3GPP, comprehensive hardware studies remain limited. Existing implementations prioritize peak throughput through extensive parallelism, which imposes substantial area overheads and restricts viability in resource-constrained 5G nodes. Modern systems further complicate this by requiring authenticated encryption, where integrity via Galois-Hash (GHASH) operates alongside encryption and introduces uncharacterized architectural burdens. In particular, area-efficiency trade-offs between standalone SNOW-V encryption and combined encryption-authentication remain unquantified. Motivated by the demand for compact, high-performance security accelerators, this work conducts a thorough design-space exploration of SNOW-V-GCM architectures. This work targets minimum-area implementations while maximizing throughput which reveals optimal configurations for diverse 5G deployment scenarios.

\subsection{Contributions}
Prior hardware studies of SNOW-V have focused mainly on encryption-only implementations or high-throughput FPGA designs. However, the hardware cost of authenticated encryption with GCM, especially the GHASH/MUL$_H$ block, remains insufficiently explored. This work addresses that gap by evaluating SNOW-V-GCM across multiple adder, S-box, and GHASH architectures in 65nm CMOS for both 64-bit and 128-bit datapaths.
The key contributions of this work are summarized as follows:

\begin{itemize}
    \item A comprehensive design space exploration of SNOW-V-GCM architectures in TSMC 65nm, considering multiple architectural dimensions, including adder topologies, S-box implementations, and GHASH variants for both 64-bit and 128-bit datapaths.

    \item The design and evaluation of optimized SNOW-V-GCM architectures, including an improved 64-bit configuration achieving higher throughput with comparable area, and a 128-bit architecture that fully exploits parallelism for high-performance authenticated encryption.

    \item A detailed analysis of trade-offs across area, throughput, energy efficiency, and figure-of-merit (FOM), providing practical design guidelines and identifying optimal configurations for different 5G application requirements.
\end{itemize}

\section{Related Work}
Several studies have investigated hardware implementations of SNOW-V, primarily focusing on optimizing the keystream architecture (encryption mode only). In one of the earliest hardware design explorations \cite{caforio_melting_2022},  multiple architectural trade-offs were analyzed to achieve both lightweight and high-performance implementations. Their work demonstrated compact implementations of approximately 4.7k gate equivalents while also achieving very high throughput in aggressively parallel architectures. However, this study focuses solely on optimizing the encryption-only operation of SNOW-V.

Subsequent work has explored FPGA implementations of SNOW-V targeting high-speed communication applications. In particular, \cite{FPGAImplementation256} presents an RTL implementation and evaluates FPGA resource utilization, operating frequency, and achievable throughput for SNOW-V hardware accelerators designed for 5G security systems. These studies demonstrate the practicality of deploying SNOW-V as a high-performance hardware encryption primitive, but focus exclusively on its FPGA implementation.

Further studies \cite{snowv_opt_2024} have investigated algorithmic optimizations of internal components, particularly the LFSR update functions, to improve computational efficiency and reduce implementation overhead. In addition, commercial hardware IP implementations \cite{snowv_ip_cast} have demonstrated the capability of SNOW-V to achieve extremely high throughput on FPGA and ASIC platforms, further highlighting its suitability for high-performance cryptographic accelerators.

Only limited efforts have explored integrating SNOW-V with authenticated encryption modes. Prior work demonstrated an SNOW-V-GCM architecture with a 64-bit datapath \cite{koninck_enhancing_nodate} and a 19-cycle latency. While it establishes the feasibility of combining SNOW-V with GCM authentication, the design does not fully exploit the throughput potential of SNOW-V.

In this work, we extend this direction by exploring variations of GHASH/MUL$_H$ architectures, enabling us to derive compact SNOW-V-GCM hardware architectures. First, we present an improved 64-bit SNOW-V-GCM architecture that achieves significantly higher throughput while maintaining nearly the same area as the existing design \cite{koninck_enhancing_nodate}. Second, we introduce modifications to the 128-bit SNOW-V-GCM architecture to derive high-performance variants for authenticated encryption suitable for modern hardware security accelerators.

\begin{figure} [t]
    \centering
    \includegraphics[width=1\linewidth]{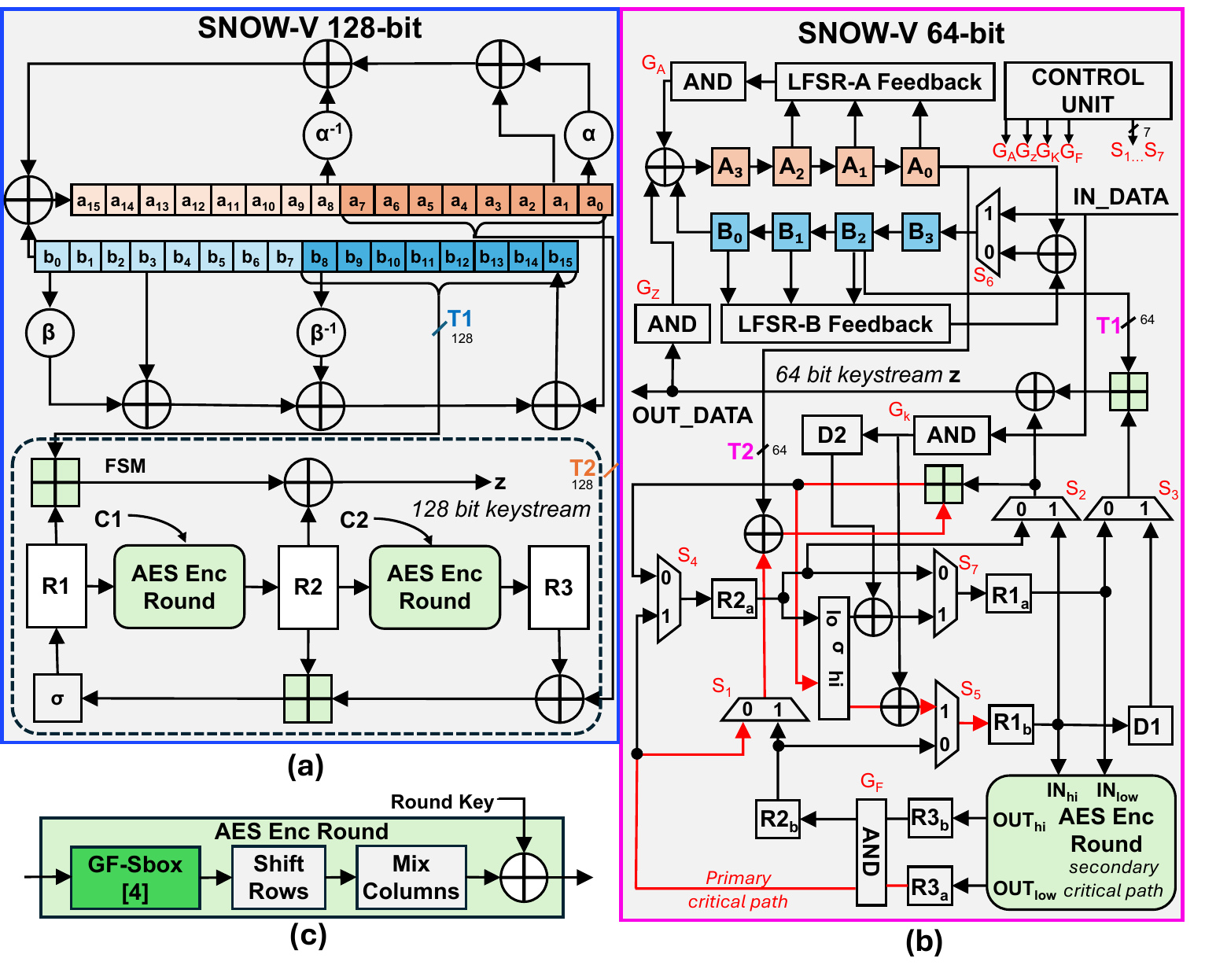}
    \vspace{-8mm}
    \caption{(a) 128-bit SNOW-V core architecture from~\cite{ekdahl_new_2019} with modified adders and AES rounds. (b) 64-bit SNOW-V core architecture from~\cite{koninck_enhancing_nodate} with similar modifications. (c) AES round modification using the GF-based S-box from~\cite{canright_very_2005}. }
    \vspace{-6mm}
    \label{fig:Architecture}
\end{figure}

\section{Design Space Analysis for Proposed Work}

SNOW-V generates a keystream using a linear feedback shift register (LFSR) combined with a finite state machine (FSM), where the FSM incorporates AES round transformations to introduce non-linearity. At each cycle, the FSM processes selected LFSR states to produce a 128-bit keystream word, while both LFSR and FSM states are updated concurrently. In GCM mode, encryption is performed by XORing the keystream with plaintext, and authentication is realized using the GHASH function over $\mathrm{GF}(2^{128})$, where each 128-bit block is iteratively processed through XOR and finite-field multiplication.

\subsection{SNOW-V Core}
The 128-bit architecture shown in Fig.~\ref{fig:Architecture}(a) operates on the native datapath of SNOW-V~\cite{ekdahl_new_2019}, generating a 128-bit keystream word per cycle. The keystream is directly XORed with the plaintext, and the resulting ciphertext is forwarded to the GHASH unit without buffering, enabling high-throughput operation. The 64-bit architecture in Fig.~\ref{fig:Architecture}(b) is derived by folding the datapath, processing each 128-bit block over two cycles. This introduces intermediate buffering and control logic to align partial outputs with the GHASH interface, reducing hardware cost at the expense of throughput.

Rather than relying on deep pipelining or parallel replication as explored in~\cite{caforio_melting_2022}, this work follows a similar direction by targeting improvements within a comparable area budget through datapath-level optimizations. While~\cite{caforio_melting_2022} primarily focuses on maximizing throughput, this work evaluates the impact of such optimizations in the context of SNOW-V-GCM architectures. In both 64-bit and 128-bit designs, the critical path is dominated by the AES round operations within the FSM and, in certain configurations, the associated adder structures. Accordingly, the modifications focus on the FSM datapath while retaining the original LFSR structure from~\cite{ekdahl_new_2019}. The AES round is implemented using a GF-based S-box~\cite{canright_very_2005}, as shown in Fig.~\ref{fig:Architecture}(c), reducing area and critical path delay. In addition, conventional adders are replaced with faster architectures, such as carry look-ahead designs, to further improve timing. These optimizations enable improved throughput and area efficiency compared to baseline SNOW-V implementations.


\begin{figure} [t]
    \centering
    \includegraphics[width=0.8\linewidth]{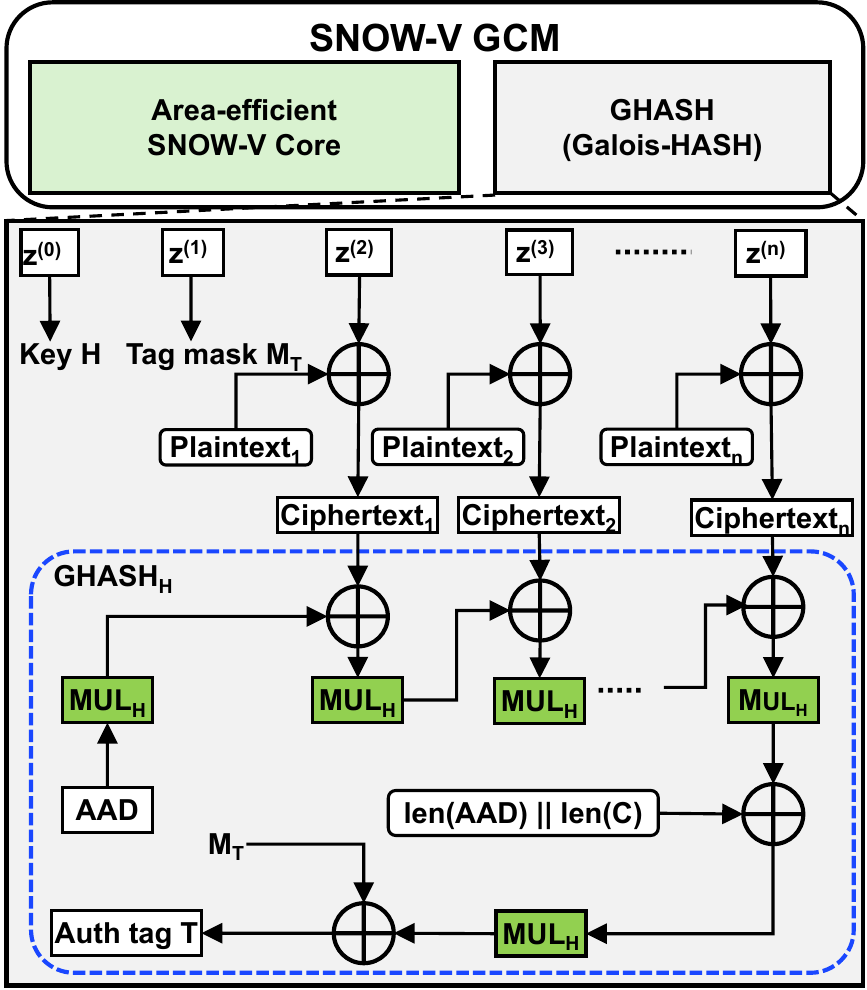}
    \vspace{-3mm}
    \caption{SNOW-V-GCM architecture based on~\cite{ekdahl_new_2019} with modified GHASH multiplication architectures.}
    \vspace{-6mm}
\label{fig:GCMArchitecture}
\end{figure}

\begin{table*}[t]
\caption{Synthesis Comparison of the SNOW-V-GCM with Different Adder and Sbox Configurations in TSMC 65nm}
\label{tab:Adders}
\centering

\scriptsize
\setlength{\tabcolsep}{3pt}
\renewcommand{\arraystretch}{1.1}

\resizebox{\textwidth}{!}{
\begin{tabular}{|c|c|c|c|c|c|c|c|c|c|c|c|c|c|c|}
\hline 
\textbf{Variant} & \textbf{Index} & \textbf{Version} 
& \multicolumn{2}{c|}{\textbf{Area$^a$ (kGE)}} 
& \multicolumn{2}{c|}{\textbf{Power$^b$ (mW)}} 
& \multicolumn{2}{c|}{\textbf{Max Freq (MHz)}} 
& \multicolumn{2}{c|}{\textbf{Throughput$^c$ (Mbps)}} 
& \multicolumn{2}{c|}{\textbf{Energy$^d$ (pJ/bit)}} 
& \multicolumn{2}{c|}{\textbf{FOM$^e$}} \\

\cline{4-15}
 & & 
 & \textbf{64-bit} & \textbf{128-bit} 
 & \textbf{64-bit} & \textbf{128-bit} 
 & \textbf{64-bit} & \textbf{128-bit} 
 & \textbf{64-bit} & \textbf{128-bit} 
 & \textbf{64-bit} & \textbf{128-bit} 
 & \textbf{64-bit} & \textbf{128-bit} \\ \hline
\multirow{6}{*}{\parbox{2cm}{\centering GHASH Baseline with \textbf{LUT based Sbox}}}
& 1 & School-book 
& 44.832 & 57.555 & 5.29 & 6.99 & 157.6 & 172.8 & 775.9 & 2457.6 & 6.82 & 2.845 & 3.271 & 6.107 \\
& 2 & Carry Select 
& 46.170 & 60.365 & 5.43 & 7.52 & 169.6 & 218.9 & 835.1 & 3113.2 & 6.5 & 2.415 & 3.332 & 6.860 \\
& 3 & Carry Look-Ahead  
& 45.188 & 57.553 & 5.26 & 7.16 & 153 & 220.3 & 753.2 & 3133.1 & 6.98 & 2.286 & 3.171 & 7.601 \\
& 4 & Carry Skip  
& 45.105 & 55.964 & 5.35 & 6.05 & 115.3 & 222.4 & 567.6 & 3163 & 9.43 & 1.913 & 2.351 & 9.341 \\
& 5 & Manchester-Carry  
& 44.990 & 60.446 & 5.30 & 7.57 & 152 & 220.7 & 747.7 & 3138.8 & 7.09 & 2.412 & 3.135 & 6.859 \\
& 6 & Kogge Stone  
& 46.205 & 58.050 & 5.47 & 7.08 & \textbf{221} & 220.7 & 1088 & 3138.8 & \textbf{5.03} & 2.256 & \textbf{4.303} & 7.636 \\ \hline

\noalign{\vskip 3pt}
\hline
\multirow{6}{*}{\parbox{2cm}{\centering GHASH Baseline with \textbf{GF based Sbox} \cite{canright_very_2005}}}
& 1 & School-book 
& 42.302 & 45.211 & 5.82 & 7.04 & 158.6 & 172.8 & 780.2 & 2458 & 7.46 & 2.86 & 3.169 & 7.734 \\
& 2 & Carry Select 
& 43.662 & 48.031 & 5.91 & 7.57 & 171 & 219 & 841.8 & 3112 & 7.02 & 2.43 & 3.263 & 8.568 \\
& 3 & Carry Look-Ahead  
& 42.650 & 45.214 & 5.70 & 7.22 & 153.3 & 213.9 & 754.7 & 3039 & 7.55 & 2.38 & 3.106 & 9.293 \\
& 4 & Carry Skip  
& 42.548 & 43.657 & 5.82 & 6.35 & 116 & 222.2 & 570.8 & 3160 & 10.2 & 2.01 & 2.304 & 11.396 \\
& 5 & Manchester-Carry  
& 42.430 & 45.704 & 5.77 & 7.13 & 154.6 & 215.7 & 760.7 & 3068 & 7.59 & 2.32 & 3.105 & 8.549 \\
& 6 & Kogge Stone  
& 43.643 & 48.135 & 5.96 & 7.62 & 214.3 & 220.6 & 1055.5 & 3136 & 5.65 & 2.43 & 4.055 & 9.431 \\ \hline

\end{tabular}
}

\begin{flushleft}
\footnotesize
a. Area in GE $=\text{Area}/1.44\,\mu m^2$ (NAND-2 Area).
b. Power reported as per Genus.
c. Throughput $= 128\,\text{bits} \times F_{\max}/\text{Latency}$. \\
d. Energy Efficiency = Power/Throughput.
e. FOM = 10$^6$/ (Area $\times$ Energy Efficiency).
\end{flushleft}
\vspace{-6mm}
\end{table*}

\subsection{GHASH Multiplier Architectures}

The GHASH function, forming the authentication component of GCM, operates over $\mathrm{GF}(2^{128})$ defined by the irreducible polynomial $p(x)=x^{128}+x^7+x^2+x+1$~\cite{dworkin2007gcm,mcgrew2004gcm}. For each input block, the intermediate hash value is XORed with the data and multiplied with a fixed hash subkey, resulting in one finite-field multiplication per iteration. As a result, the efficiency of the $\mathrm{GF}(2^{128})$ multiplier strongly influences the overall throughput of GCM-based designs, including SNOW-V GCM \cite{ekdahl_new_2019}. Due to the bit-reflected representation used in GCM, reduction is typically implemented using right-shift operations with conditional XOR using \texttt{0xE1}. To explore the design space, seven multiplier architectures are considered, spanning digit-serial, lookup-based, Karatsuba-based, and fully combinational approaches.

\subsubsection{Baseline}
The baseline architecture adopts a digit-serial multiplier with a 32-bit digit size~\cite{song1998finitefield}, faithfully reproducing the NIST SP 800-38D reference GHASH construction~\cite {dworkin2007gcm}. Each cycle evaluates 32 Horner iterations in parallel, with modular reduction fused directly into the shift recurrence. The architectural throughput is governed by a fixed execution latency\footnote{refers to multiplication latency inside the GHASH/MUL$_H$} of 4 clock cycles. The variant serves as the verification anchor and the normalisation reference for all relative metrics reported in this work.

\subsubsection{Compact}
This variant narrows the digit size to 4 bits, instantiating the area-optimised nibble-wide GHASH multiplier~\cite{meloni2011ghash}. The resulting datapath is approximately one-eighth the combinational width of the baseline, yielding a markedly shorter critical path and reduced switching activity. The reduced datapath width necessitates an operational window of 32 clock cycles$^1$ per multiplication. The variant is positioned as the area and power-extreme operating point of the design space, well-suited to constrained embedded and IoT deployments.

\subsubsection{Shoup-Nibble}
This variant implements the table-based universal-hash multiplier of Shoup~\cite{shoup1996hash}, explicitly recommended for software GHASH~\cite{mcgrew2004gcm}. A precomputed table of 16 entries replaces the conditional XOR network of the bit-shift family, exchanging arithmetic complexity for a small memory footprint. The iterative retrieval of precomputed nibbles results in a deterministic latency of 32 clock cycles$^1$. The constant per-cycle activity profile and short, uniform critical path render this variant attractive for side-channel-resistant embedded SoCs. 

\begin{figure}[!b]
    \vspace{-5mm}
    \centering
    \includegraphics[width=1\linewidth]{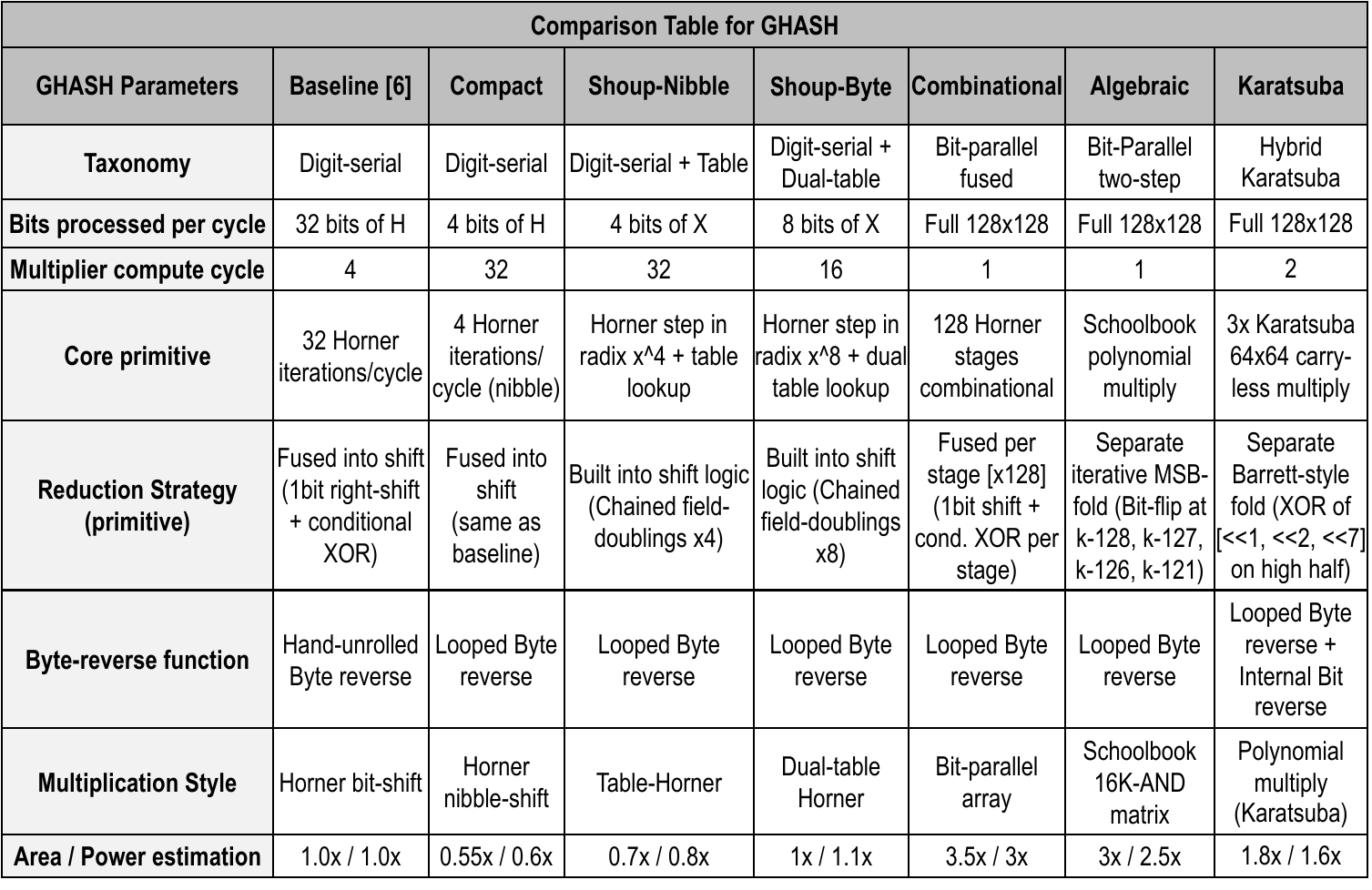}
    \vspace{-8mm}
    \caption{Comparison of the implemented GHASH versions in the design space analysis of SNOW-V-GCM}
    \label{fig:GHASHTable}
\end{figure}

\subsubsection{Shoup-Byte}
This variant generalises the lookup-based method to an 8-bit operand window, an extension foreseen by Shoup~\cite{shoup1996hash,gueron2014aesgcm}. Two precomputed tables are evaluated in parallel each cycle, enabling byte-level processing while preserving the modest footprint and predictable activity of the nibble-based variant, since synthesis aggressively shares XOR cones between the derived tables. Doubling the operand window effectively halves the temporal cost to 16 clock cycles$^1$. The design lies at the most balanced point on the survey's throughput-area-power Pareto front.

\subsubsection{Combinational}
The combinational variant realises the latency-minimal limit of the design space through a fully unrolled bit-parallel multiplier~\cite{mastrovito1991vlsi}, structurally analogous to the pipelined GCM construction in~\cite{satoh2007gcm}. Multiplication and reduction are fused into a single combinational chain, which establishes a lower bound of 1 cycle$^1$ per operation but exposes the timing penalty of the fused bit-parallel construction. The variant is included as a controlled reference against which the algebraic two-step formulation is evaluated. 

\subsubsection{Algebraic Multiplier}
The algebraic variant instantiates the canonical two-step classical multiplier in~\cite{paar1994vlsi}, with explicit modular reduction in the iterative form~\cite{hankerson2004ecc}. Separating polynomial multiplication from reduction yields a logarithmic-depth XOR tree in place of the linear-depth chain of the fused bit-parallel design, producing a substantially flatter timing profile and maintaining a single-cycle multiplication latency. At the same latency$^1$ as the combinational variant, this construction admits a meaningfully higher~$f_{\max}$, demonstrating the value of an explicitly decoupled architecture in the latency-extreme regime. 

\subsubsection{GHASH Karatsuba-Based Multiplier}
The Karatsuba variant follows the hybrid multiplier paradigm~\cite{paar1994vlsi}, applying the Karatsuba--Ofman identity~\cite{karatsuba1962multiplication} to reduce a 128$\times$128 carry-less product to three 64$\times64$ sub-products. Reduction is performed in a separate folding stage, as in modern instruction-set extensions of GCM~\cite{gueron2010}, with the same architectural precedent in constant-time software AES-GCM~\cite{kasper2009fasteraesgcm}. The decoupling of multiplication and reduction allows independent optimization of each and is reconciled over a 2-cycle$^1$ execution interval. Thus, the variant lies at the throughput-oriented design point in the survey.

The architectures presented span a wide design space, from highly serialized implementations to fully parallel structures, enabling systematic exploration of trade-offs between area, latency, and throughput in $\mathrm{GF}(2^{128})$ multiplication.

\section{Results}
This section presents the results of the design-space exploration for the SNOW-V-GCM implemented in TSMC 65 nm technology under the worst corner. As discussed earlier, multiple architectural configurations are evaluated by varying adder structures, S-box implementations, and GHASH designs. The resulting design points highlight trade-offs across throughput, area, energy efficiency, and overall system performance.

\vspace{-1mm}
\subsection{Adders}
For the SNOW-V-GCM, multiple adder architectures are explored as part of the design space, including conventional ripple (schoolbook) addition, carry select, carry look-ahead, carry skip, Manchester carry, and Kogge-Stone adders in Table \ref{tab:Adders}. These adders are selected due to their simplicity and relatively low power consumption compared to more complex arithmetic structures. To ensure fair comparison, all adder variants are evaluated using a LUT-based S-box and a baseline GHASH implementation as in~\cite{koninck_enhancing_nodate}.

For the 64-bit SNOW-V-GCM architecture with a 13-cycle latency with baseline GHASH and LUT-based Sbox, the schoolbook and Manchester carry adders achieve the lowest area, at about 44.9\,kGE. 
The carry look-ahead adder achieves the lowest power consumption of 5.29\,mW. The Kogge-Stone adder provides the highest throughput of 1088\,Mbps and the best energy efficiency across all categories of 5.03\,pJ/bit. Consequently, it achieves the highest figure of merit (FOM) of 4.303, indicating the most favorable trade-off between throughput, area, and energy among all the evaluated 64-bit designs.

For the 128-bit SNOW-V-GCM architecture with 9-cycle latency, the carry-skip adder achieves the lowest area of 55.9\,kGE and the lowest power consumption of 6.05\,mW. In addition, it delivers the highest throughput of 3163\,Mbps and the best energy efficiency of 1.913\,pJ/bit. As a result, the carry-skip adder achieves the highest FOM of 9.341 among the evaluated 128-bit variants in Table \ref{tab:Adders} top. Overall, the carry-skip adder is the most suitable 128-bit architecture with a LUT-based S-box and baseline GHASH. These results indicate that the choice of adder can be tailored based on application-specific requirements.
\vspace{-1mm}
\subsection{S-Box}
For the SNOW-V-GCM architecture, two S-box implementations are evaluated. Table \ref{tab:Adders} top presents results using a LUT-based S-box, while Table \ref{tab:Adders} bottom replaces it with a GF-based S-box as proposed in~\cite{canright_very_2005}, keeping the same set of adder architectures.

For the 64-bit SNOW-V-GCM architecture (13-cycle latency), using the GF-based S-box reduces area across all configurations, with most designs occupying approximately 42\,kGE. The power consumption shows a slight increase, ranging between 5.8--6\,mW compared to the LUT-based implementation. A marginal reduction in throughput is observed, with the Kogge-Stone adder achieving 1055.5\,Mbps. The energy efficiency slightly degrades to 5.65\,pJ/bit for the Kogge-Stone configuration. Despite these changes, the overall performance trend remains consistent, with the Kogge-Stone adder still providing the highest FOM of 4.055.

For the 128-bit SNOW-V-GCM architecture (with a latency of 9 cycles), a similar trend is observed. The carry skip adder continues to outperform other configurations, achieving an area of 43.65\,kGE, power consumption of 6.35\,mW, throughput of 3160\,Mbps, and energy efficiency of 2.01\,pJ/bit. This results in an FOM of 11.396, maintaining its dominance across all evaluated metrics. Overall, the GF-based S-box contributes to area reduction while preserving the performance hierarchy across different adder architectures.
\vspace{-1mm}
\subsection{GHASH}
Table \ref{tab:GhashdataTable} extends the exploration by varying GHASH architectures while keeping the GF-based S-box fixed.

For the 64-bit SNOW-V-GCM architecture, the most area-efficient configuration is obtained using the compact GHASH variant, achieving an area of approximately 32\,kGE. The lowest power consumption is observed with the carry-look-ahead adder configuration, at 4.42\,mW. The highest operating frequency is achieved with the baseline GHASH implementation with LUT-based Sbox reaching up to 221\,MHz. In terms of throughput, the best performance is achieved with Karatsuba or algebraic GHASH variants combined with the Kogge-Stone adder, reaching up to 1375.4\,Mbps. From an energy perspective, the baseline GHASH with the LUT-based Sbox and Kogge-Stone adder provides the best efficiency at 5.03\,pJ/bit. Overall, the baseline GHASH with the LUT-based Sbox and Kogge-Stone adder achieves the highest FOM of 4.303 for the 64-bit architecture.

For the 128-bit SNOW-V-GCM architecture, the minimum-area configuration and lowest power is achieved using the compact GHASH with a carry look-ahead adder having 34.2\,kGE and 5.886\,mW respectively. The highest operating frequency and throughput is achieved using combinational GHASH implementation with Kogge-Stone adder, reaching up to 222.5\,MHz and 28.224\,Gbps respectively. The best energy efficiency is achieved by combining the algebraic GHASH with a carry-look-ahead adder, reaching 0.41\,pJ/bit. Overall, the algebraic GHASH architecture outperforms the other architectures, achieving the highest FOM of 30.145, primarily due to its single-cycle latency and significantly lower energy.

\begin{table*}[t]
\caption{Synthesis Comparison of the SNOW-V-GCM with Different GHASH Configurations in TSMC 65nm}
\label{tab:GhashdataTable}
\centering

\scriptsize
\setlength{\tabcolsep}{3pt}
\renewcommand{\arraystretch}{1.2}

\begin{tabular}{|c|c|c|c|c|c|c|c|c|c|c|c|c|c|}
\hline 
\textbf{GHASH Variant} & \textbf{Adder}
& \multicolumn{2}{c|}{\makecell{\textbf{Area}$^a$\\(kGE)}}
& \multicolumn{2}{c|}{\makecell{\textbf{Power}$^b$\\(mW)}}
& \multicolumn{2}{c|}{\makecell{\textbf{Fmax}\\(MHz)}}
& \multicolumn{2}{c|}{\makecell{\textbf{Throughput}$^c$\\(Mbps)}}
& \multicolumn{2}{c|}{\makecell{\textbf{Energy}$^d$\\(pJ/b)}}
& \multicolumn{2}{c|}{\makecell{\textbf{FOM}$^e$}} \\

\cline{3-14} with GF-based Sbox
& 
& \textbf{64-bit} & \textbf{128-bit}
& \textbf{64-bit} & \textbf{128-bit}
& \textbf{64-bit$^*$} & \textbf{128-bit}
& \textbf{64-bit} & \textbf{128-bit}
& \textbf{64-bit$^*$} & \textbf{128-bit}
& \textbf{64-bit$^*$} & \textbf{128-bit} \\ \hline

\multirow{5}{*}{\parbox{2cm}{\centering Compact}} 
& School-book  
& \textbf{31.344} & 34.282 & 4.488 & 5.953 & 157.5 & 172.8 & 245.9 & 2458 & 18.3 & 2.42 & 1.743 & 12.053 \\
& Carry Select  
& 32.715 & 37.103 & 4.671 & 6.470 & 170.4 & 218.9 & 266.0 & 3111 & 17.6 & 2.08 & 1.737 & 12.958 \\
& Carry Look-Ahead  
& 31.655 & \textbf{34.238} & \textbf{4.419} & \textbf{5.886} & 155.2 & 213.9 & 242.3 & 3039 & 18.2 & 1.94 & 1.736 & 15.055 \\
& Carry Skip  
& 31.653 & 35.008 & 4.558 & 6.091 & 115.6 & 148.4 & 180.4 & 2111 & 25.3 & 2.89 & 1.249 & 9.884 \\
& Kogge Stone  
& 32.739 & 37.206 & 4.705 & 6.551 & 215.3 & 220.6 & 336.1 & 3136 & 14.0 & 2.09 & 2.182 & 12.860 \\ \hline

\multirow{5}{*}{\parbox{2cm}{\centering SHOUP Nibble}}
& School-book  
& 32.848 & 35.499 & 4.778 & 6.178 & 157.5 & 172.8 & 234.4 & 585 & 20.4 & 10.57 & 1.492 & 2.665 \\
& Carry Select  
& 34.159 & 38.722 & 4.853 & 6.891 & 165.0 & 218.9 & 245.6 & 727 & 19.7 & 9.48 & 1.486 & 2.724 \\
& Carry Look-Ahead  
& 32.880 & 35.497 & 4.569 & 6.159 & 168.5 & 213.9 & 250.7 & 726 & 18.2 & 8.48 & 1.671 & 3.322 \\
& Carry Skip  
& 33.042 & 36.227 & 4.734 & 6.336 & 113.9 & 148.4 & 169.5 & 499 & 27.9 & 12.71 & 1.085 & 2.172 \\
& Kogge Stone  
& 34.144 & 38.425 & 4.888 & 6.796 & 215.2 & 220.6 & 320.3 & 730 & 15.3 & 9.32 & 1.914 & 2.792 \\ \hline

\multirow{5}{*}{\parbox{2cm}{\centering SHOUP Byte}}
& School-book  
& 38.487 & 41.105 & 5.168 & 6.585 & 157.5 & 176.1 & 373.2 & 992 & 13.9 & 6.63 & 1.869 & 3.669 \\
& Carry Select  
& 39.798 & 44.331 & 5.236 & 7.297 & 164.9 & 218.8 & 390.8 & 1233 & 13.4 & 5.92 & 1.875 & 3.810 \\
& Carry Look-Ahead  
& 38.518 & 41.107 & 4.952 & 6.562 & 168.5 & 213.9 & 399.4 & 1229 & 12.4 & 5.34 & 2.094 & 4.556 \\
& Carry Skip  
& 38.681 & 41.836 & 5.118 & 6.743 & 114.0 & 151.5 & 270.2 & 847 & 18.9 & 7.96 & 1.368 & 3.003 \\
& Kogge Stone  
& 39.782 & 44.034 & 5.271 & 7.202 & 215.3 & 220.5 & 510.0 & 1238 & 10.3 & 5.81 & 2.441 & 3.909 \\ \hline

\multirow{5}{*}{\parbox{2cm}{\centering Combinational}}
& School-book  
& 79.551 & 80.751 & 10.296 & 11.988 & 157.6 & 178.3 & 1008.6 & 22540 & 10.2 & 0.53 & 1.232 & 23.260 \\
& Carry Select  
& 80.869 & 83.635 & 10.000 & 12.542 & 177.6 & 221.6 & 1136.6 & 28006 & 8.8 & 0.45 & 1.405 & 26.791 \\
& Carry Look-Ahead  
& 79.591 & 80.468 & 9.784 & 11.836 & 189.2 & 221.0 & 1210.9 & 27379 & 8.08 & 0.43 & 1.555 & 28.841 \\
& Carry Skip  
& 79.741 & 81.479 & 9.886 & 12.141 & 119.9 & 152.2 & 767.3 & 19392 & 12.9 & 0.62 & 0.972 & 19.672 \\
& Kogge Stone  
& 80.838 & 83.675 & 10.043 & 12.570 & 214.9 & \textbf{222.5} & \textbf{1375.4} & \textbf{28224} & 7.3 & 0.45 & 1.695 & 26.760 \\ \hline

\multirow{5}{*}{\parbox{2cm}{\centering Algebraic}}
& School-book  
& 79.263 & 80.606 & 9.057 & 11.456 & 157.6 & 176.15 & 1008.6 & 22547 & 8.99 & 0.51 & 1.403 & 24.325 \\
& Carry Select  
& 80.582 & 83.496 & 8.850 & 12.011 & 177.6 & 218.77 & 1136.6 & 28003 & 7.79 & 0.43 & 1.593 & 27.918 \\
& Carry Look-Ahead  
& 79.305 & 80.323 & 8.617 & 11.320 & 189.2 & 213.95 & 1210.9 & 27385 & 7.12 & \textbf{0.41} & 1.771 & \textbf{30.145} \\
& Carry Skip  
& 79.454 & 81.335 & 8.735 & 11.605 & 119.9 & 151.47 & 767.4 & 19388 & 11.37 & 0.60 & 1.107 & 20.600 \\
& Kogge Stone  
& 80.551 & 83.536 & 8.892 & 12.04 & 214.9 & 220.46 & \textbf{1375.4} & 28219 & 6.47 & 0.43 & 1.919 & 28.167 \\ \hline

\multirow{5}{*}{\parbox{2cm}{\centering Karatsuba}}
& School-book  
& 69.784 & 72.446 & 9.939 & 11.633 & 100.1 & 100.1 & 533.9 & 1601 & 18.6 & 7.24 & 0.771 & 1.907 \\
& Carry Select  
& 71.095 & 75.669 & 10.014 & 12.347 & 100.1 & 100.1 & 533.9 & 1601 & 18.7 & 7.68 & 0.752 & 1.721 \\
& Carry Look-Ahead  
& 69.816 & 72.445 & 9.734 & 11.615 & 100.1 & 100.1 & 533.9 & 1601 & 18.2 & 7.24 & 0.787 & 1.907 \\
& Carry Skip  
& 69.978 & 73.174 & 9.900 & 11.791 & 100.1 & 100.1 & 533.9 & 1601 & 18.5 & 7.37 & 0.772 & 1.854 \\
& Kogge Stone  
& 71.080 & 75.372 & 10.054 & 12.251 & 100.1 & 100.1 & 533.9 & 1601 & 18.9 & 7.68 & 0.744 & 1.728 \\ \hline

\end{tabular}

\begin{flushleft}
\footnotesize
a. Area in GE $=\text{Area}/1.44\,\mu m^2$ (NAND-2 Area).
b. Power reported as per Genus.
c. Throughput $= 128\,\text{bits} \times F_{\max}/\text{Latency}$. \\
d. Energy Efficiency = Power/Throughput.
e. FOM = 10$^6$/ (Area $\times$ Energy Efficiency). $^*$Refer to Table I for the optimal metric values
\end{flushleft}

\vspace{-6mm}
\end{table*}

\begin{figure}[b]
    \vspace{-6mm}
    \centering
    \includegraphics[width=1\linewidth]{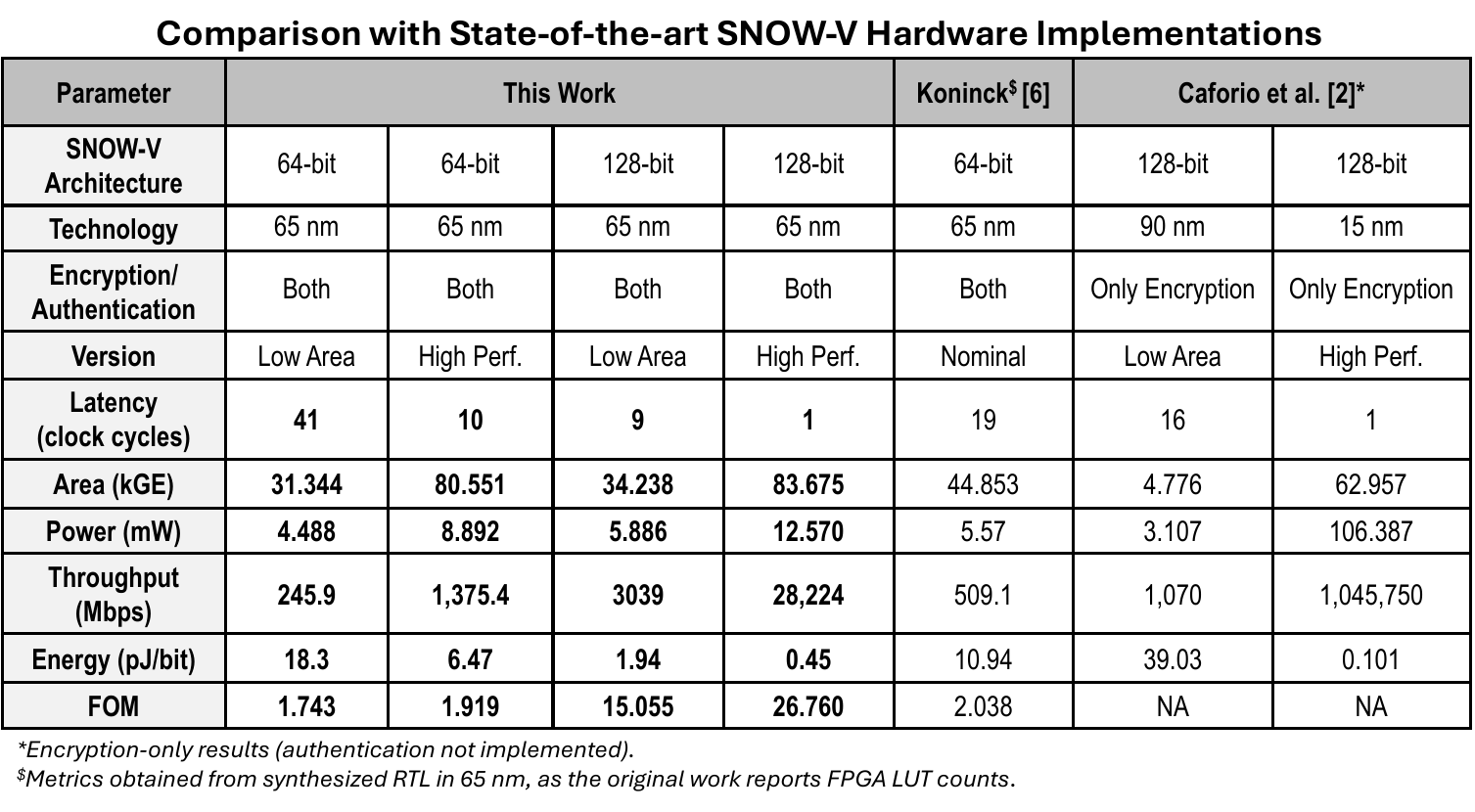}
    \vspace{-8mm}
   \caption{Comparison of proposed work with State-of-the-art SNOW-V hardware implementations.}
   \label{fig:Comparison}
\end{figure}

\section{Conclusion}
This work presents a design-space exploration of SNOW-V-GCM architectures in TSMC 65\,nm for high-performance authenticated encryption. Architectural dimensions including adder topologies, S-box implementations, and GHASH variants are evaluated across 64-bit and 128-bit datapaths. While 64-bit designs offer improved area efficiency, 128-bit architectures consistently achieve higher throughput. Arithmetic unit selection strongly impacts overall efficiency, with Kogge–Stone and carry-skip adders emerging as favorable choices for 64-bit and 128-bit designs, respectively. In addition, GHASH/MUL$_H$ architectures are shown to be a primary determinant of system throughput, with optimized and combinational variants significantly improving performance and figure of merit. GF-based S-box implementations further reduce area with minimal impact on performance.

Compared to prior SNOW-V implementations ~\cite{caforio_melting_2022},~\cite{koninck_enhancing_nodate}, the proposed designs achieve both lower area and higher performance, with improved latency over existing 64-bit SNOW-V-GCM architectures. The results further show that, despite high-throughput encryption cores, overall system performance remains bounded by GHASH/MUL$_H$ design choices. These observations highlight key trade-offs and provide practical guidelines for selecting SNOW-V-GCM configurations for 5G applications such as Open RAN, edge base stations, private 5G networks, and high-throughput secure communication systems.

\bibliographystyle{ieeetr}
\bibliography{ISVLSI2026}

\end{document}